\documentclass[letterpaper]{article} 
\usepackage{aaai2027}  
\usepackage[hyphens]{url}  
\usepackage{graphicx} 
\usepackage{natbib}  
\usepackage{caption} 
\usepackage{booktabs}
\usepackage{amsmath}
\usepackage{xcolor}
\usepackage{colortbl}
\definecolor{keyrow}{gray}{0.92}
\usepackage{tikz}
\usetikzlibrary{positioning,arrows.meta,fit,backgrounds}
\usepackage{fvextra}
\usepackage{xcolor}
\usepackage[most]{tcolorbox}
\definecolor{lightblue}{RGB}{173,216,230}
\usepackage{booktabs}
\usepackage{tabularx}
\usepackage{array}
\usepackage{float}



\title{Software Professionals and AI: \\ A Thinking Partner or a Substitute for Human Reasoning?}

\author{
    Italo Santos\textsuperscript{\rm 1},
    Cleyton Magalhães\textsuperscript{\rm 2},
    Ronnie de Souza Santos\textsuperscript{\rm 3}
}
\affiliations{
    \textsuperscript{\rm 1}University of Hawai‘i at Mānoa, USA\\
    \textsuperscript{\rm 2}Universidade Federal Rural de Pernambuco, Brazil\\
    \textsuperscript{\rm 3}University of Calgary, Canada\\
    isantos3@hawaii.edu,
    cleyton.vanut@ufrpe.br,
    ronnie.desouzasantos@ucalgary.ca
}

\begin{document}

\maketitle

\begin{abstract}
Is human-AI collaboration in software engineering helping professionals become better problem solvers, or simply making it easier to complete tasks without fully understanding them? As AI becomes part of everyday software development, understanding how professionals engage with technical reasoning and evaluate generated solutions becomes important. To investigate this relationship, we surveyed 239 software professionals from 30 countries, capturing different levels of AI usage frequency. We investigated two research questions: how professionals perceive AI's influence on their technical understanding, problem solving, and critical evaluation practices, and how these perceptions vary with usage frequency. Our findings show that most participants perceive improvements in technical understanding and problem solving, although many also acknowledge completing tasks without fully understanding them and spending less effort on technical details. Most professionals report critically evaluating AI outputs and treating them as starting points rather than final solutions. However, those who use AI more frequently are more likely to report completing work without full understanding and less likely to report critical evaluation. Greater usage frequency does not consistently correspond to greater perceived improvements in problem solving. These findings point to a tension in human-AI collaboration: AI may support technical work without necessarily strengthening the knowledge needed to perform it independently. As AI systems assume greater responsibility for software development tasks, understanding how professionals retain technical judgment and exercise meaningful oversight becomes an important research direction.
\end{abstract}


\textbf{Data Availability}:~\url{https://figshare.com/s/b281187ce38b4dcd4930}

\section{Introduction}

People have long relied on technology to help them perform tasks, access information, solve problems, and make decisions. Beyond supporting specific activities, technology also shapes human behavior and social practices, with effects that depend on how technological systems are designed and used~\cite{brey2018strategic}. 
Artificial intelligence (AI) has extended this relationship to activities involving reasoning and judgment, providing recommendations that support human decision-making~\cite{klingbeil2024trust,kim2025fostering} and allowing individuals to delegate tasks that would otherwise require their own cognitive effort~\cite{yankouskaya2024chatgpt}. However, such assistance introduces questions about appropriate reliance, particularly when individuals accept incorrect AI recommendations~\cite{passi2022overreliance}. Individuals may follow AI advice even when it contradicts available information or their own judgment~\cite{klingbeil2024trust}, while explanations accompanying AI responses may increase reliance on both correct and incorrect answers~\cite{kim2025fostering}.

This relationship between people and technology extends across different contexts of society, including education, professional work, and the development of technology itself~\cite{zhai2024effects,kosmyna2025your}. Software engineering represents one such context, where professionals develop technological systems while also relying on tools to support their work. More recently, large language models (LLMs) have become part of software development activities, including requirements analysis, code generation, debugging, testing, and program comprehension~\cite{fan2023large,hou2024large,zheng2025towards}. Beyond supporting productivity and learning, these tools let developers delegate implementation tasks and interact with generated solutions rather than producing every solution independently~\cite{coutinho2024role,santos2025model,ullrich2025requirements,maatta2026generative}.

While AI assistance can reduce the cognitive effort required to complete tasks~\cite{yankouskaya2024chatgpt}, delegating cognitive activities may also influence how individuals engage in independent reasoning and learning~\cite{kosmyna2025your,zhai2024effects}. Overreliance on AI has been associated with difficulties in critical thinking, analytical reasoning, and independent judgment, while AI assistance may also support learning and problem solving~\cite{zhai2024effects,kosmyna2025your,kim2025fostering}. Similar tensions emerge in software engineering, where professionals perceive AI as a learning aid but also report possible skill deterioration and reduced independent thinking~\cite{maatta2026generative}. Yet, how software professionals perceive AI's influence on their technical understanding, problem-solving skills, and critical evaluation practices remains insufficiently characterized, including whether these perceptions differ according to frequency of AI use. To investigate these aspects, we address the following research questions (RQs):

\begin{tcolorbox}[
    enhanced,
    colback=lightblue!25,
    colframe=black!70!black,
    boxrule=0.8pt,
    arc=1.5pt,
    left=7pt,
    right=7pt,
    top=7pt,
    bottom=7pt,
    before skip=8pt,
    after skip=8pt,
]
\noindent\textbf{RQ1.} How do software professionals perceive the influence of AI tools on their technical understanding, problem solving skills, and critical evaluation practices?

\vspace{5pt}

\noindent\textbf{RQ2.} How do software professionals' perceptions of AI's influence on these capabilities vary by frequency of AI use?
\end{tcolorbox}

To answer these questions, we explore the experiences of software professionals using AI tools, focusing on their perceptions of independent reasoning and differences associated with usage frequency. This study contributes to research on human-AI collaboration by providing empirical evidence of how professionals perceive AI as a means of supporting or substituting for their cognitive capabilities, with implications for understanding human autonomy and responsibility in software development.

\section{Background}

AI has supported software engineering activities for several years, but LLMs have expanded the types of tasks these systems can perform~\cite{fan2023large,hou2024large}. Developers can now use natural language to request code, obtain explanations of existing implementations, identify potential errors, and generate tests or documentation~\cite{zheng2025towards}. Rather than interacting only with tools designed for specific activities, they can also use conversational interfaces to ask questions, provide additional instructions, and refine generated outputs. These capabilities are available through standalone applications and tools integrated into development environments, creating new opportunities for AI assistance during programming activities~\cite{santos2025model}.

Writing code is no longer the only way developers can contribute to an implementation. They may describe what they want to achieve, ask an LLM to propose a solution, and refine the result through successive interactions. These practices add activities to software development, including preparing instructions, providing context, and evaluating generated solutions~\cite{ullrich2025requirements}. However, developers remain responsible for deciding whether these outputs satisfy project requirements and how they should be incorporated into existing systems. Software professionals report using LLMs to support programming and learning, alongside difficulties involving inaccurate suggestions and insufficient contextual information~\cite{santos2025model}. Although productivity benefits have also been reported~\cite{coutinho2024role}, these experiences suggest that AI assistance can require additional verification and correction.

The distribution of work between developers and AI systems may therefore vary according to how these tools are used. Some activities can involve direct implementation by developers, while others may involve generating, reviewing, and modifying solutions proposed by LLMs~\cite{ullrich2025requirements,santos2025model}. Assessing generated outputs remains important, especially when suggestions contain errors or fail to account for project requirements~\cite{santos2025model,khati2025mapping}. These changes are also reflected in how professionals describe their roles and expertise. Some perceive generative AI as a useful resource for productivity and learning, while others question its implications for professional skills and development practices~\cite{maatta2026generative}. Rather than following a single pattern, collaboration with LLMs can involve different combinations of human involvement, task delegation, and evaluation.

\section{Methodology}
\label{sec:method}

We conducted a survey to understand how software professionals perceive AI's influence on their technical understanding, problem solving, and evaluation of generated solutions. The study follows established recommendations for survey research in software engineering~\cite{linaker2015guidelines,ralph2020empirical}. Although the questionnaire covers several aspects of AI use in professional software development, this paper focuses on perceptions of how AI supports or substitutes for activities that would otherwise require independent reasoning.

\subsection{Questionnaire Design}

The questionnaire was developed as part of a broader investigation of how AI is changing software development work. We drew on established measures of technostress~\cite{ragu2008consequences} and their adaptation to AI use~\cite{litan2025mental}, along with questions on professional confidence, AI dependence, work and skill quality, competitive pressure, career insecurity, and emotional responses to AI. The research team reviewed the questions through several iterations to improve their clarity and relevance to software professionals. For this paper, we selected six statements from the work and skill quality section. These statements address whether AI helps professionals understand technical concepts, complete work without fully understanding it, use generated answers as starting points, evaluate generated code, improve debugging and problem solving, and reduce the effort spent understanding technical work. Responses were collected using a five-point Likert scale, ranging from 1 (\textit{Strongly disagree}) to 5 (\textit{Strongly agree}). The questionnaire also collected demographic and professional information, including participants' experience, roles, and frequency of AI use. These questions allow us to investigate whether perceptions differ according to how often professionals use AI.

\subsection{Pilot Study}
Before collecting data, we tested the questionnaire with three software professionals. They provided feedback on the wording and clarity of the questions, the survey flow, and the time required to complete it. We made minor adjustments based on their feedback, and pilot responses were excluded from the final dataset. The final questionnaire is presented in Table~\ref{tab:questionnaire}.

\begin{table}[t]
\centering
\caption{Survey questions used in this study}
\label{tab:questionnaire}
\footnotesize
\setlength{\tabcolsep}{4pt}
\renewcommand{\arraystretch}{1.02}
\begin{tabularx}{\columnwidth}{@{}lX@{}}
\toprule
\textbf{ID} & \textbf{Question or Statement} \\
\midrule

\multicolumn{2}{@{}l}{\textbf{AI Experience and Usage}} \\
AI1 & How much experience do you have using AI tools such as ChatGPT, GitHub Copilot, Gemini, or Claude? \\
AI2 & How often do you use AI tools for professional software development activities? \\

\addlinespace[3pt]
\multicolumn{2}{@{}l}{\textbf{Work and Skill Quality}} \\
WQ1 & Using AI helps me understand difficult technical concepts. \\
WQ2 & AI tools sometimes allow me to complete technical work without fully understanding it. \\
WQ3 & I use AI-generated answers as a starting point rather than a final solution. \\
WQ4 & I critically evaluate AI-generated code before using it. \\
WQ5 & AI use has improved my debugging and problem-solving skills. \\
WQ6 & AI use has reduced the amount of effort I spend understanding the technical aspects of my work. \\

\addlinespace[3pt]
\multicolumn{2}{@{}l}{\textbf{Demographic and Professional Information}} \\
D1 & Country where you are currently working \\
D2 & Gender \\
D3 & What is your current professional role? \\
D4 & How many years of professional experience do you have in software development or related activities? \\
D5 & Which software development activities do you use AI tools for? Select all that apply. \\
D6 & Have you received formal instruction or training from your employer on how to use AI tools responsibly at work? \\
D7 & How clear are your organization's rules or policies regarding the use of AI tools? \\
D8 & Approximately how large is the organization where you currently work? \\

\bottomrule
\end{tabularx}
\end{table}

\subsection{Sampling and Recruitment}

We recruited software professionals through three approaches: Prolific, an industry partner, and professional networks. These approaches combined purposive, convenience, and referral chain sampling~\cite{baltes2022sampling}. Prolific allowed us to reach professionals working in software engineering and related computing activities across different geographic regions~\cite{reid2022software,russo2022recruiting}. Our industry partner, a large software company in South America, provided access to professionals working across development teams and projects. We also invited participants through professional contacts and referrals. Data collection took place in two four-week rounds, during the second semester of 2025 and the first semester of 2026. The questionnaire was administered through Qualtrics. Recruitment sources were not retained at the participant level to preserve anonymity and maintain a common analytical dataset. Consequently, we cannot determine how many valid responses came from each recruitment approach. After eligibility screening and quality assessment, 239 responses were retained. Because recruitment relied on non-probability sampling, the sample provides evidence of the experiences and perceptions of participating professionals but cannot be considered statistically representative of the broader software engineering population.

\subsection{Data Quality}

We assessed participants' eligibility using their reported professional roles, software development experience, AI experience, and the activities for which they used AI. For Prolific participants, these checks were conducted independently of the platform's screening criteria, since self-reported eligibility does not necessarily establish relevant professional experience~\cite{reid2022software,alami2024you}. We also reviewed response completeness and consistency, attention-check results, unusually short completion times relative to the pilot, and the relevance of answers to open-ended questions. Responses were excluded when the available information indicated that eligibility requirements were not met or that the submission was insufficiently reliable for analysis. These procedures followed recommendations for assessing the quality of online responses in software engineering studies~\cite{danilova2021you,alami2024you}.

\subsection{Data Analysis}
We used descriptive statistics to analyze responses to the six work and skill quality statements. For RQ1, we calculated frequencies and percentages for each response category to describe how software professionals perceive AI's influence on their technical understanding, problem solving, and evaluation practices. We analyzed each statement separately because they address different aspects of working with AI, including perceived benefits, reduced cognitive effort, and continued human evaluation. For RQ2, we compared the distribution of responses across participants' reported frequency of AI use. We used frequencies and percentages to identify differences in how professionals perceive AI's influence according to their usage patterns. Our analysis focuses on describing these patterns rather than establishing causal relationships between AI use and professional capabilities.

\subsection{Ethics}
The study followed institutional research ethics guidelines. Participation was voluntary, and informed consent was obtained before participants completed the questionnaire. The survey was anonymous, and no personally identifiable information was collected or stored. Participants could withdraw before submitting their responses.

\subsection{Threats to Validity}
\label{sec:limit}
\textbf{Construct validity:} Our six statements capture professionals' perceptions of AI use rather than directly measuring changes in technical competence or the effectiveness of their evaluation practices. As the data are self-reported, responses may be influenced by recall, social desirability, and differences in how participants interpret the statements. \textbf{Internal validity:} Our cross-sectional survey captures perceptions at a single point in time. Therefore, we cannot determine whether frequent AI use influences technical reasoning or whether professionals with different working practices use AI more frequently. Comparisons across usage frequencies are descriptive and should not be interpreted as statistically significant differences. \textbf{External validity:} Participants were recruited through non-probability sampling, and most worked as software developers or engineers. In addition, the number of participants varied across usage frequency groups. Therefore, we do not claim statistical generalizability to the broader population of software professionals. Instead, we describe the sample and study context to allow readers to assess the transferability of our findings to other software engineering settings.

\section{Results}

Our sample included 239 software professionals from 30 countries across six continents. The largest groups were from Brazil (52/239), the United States (24/239), India (19/239), the United Kingdom (19/239), Canada (15/239), and Spain (15/239). Other participants came from Germany (12/239), Poland (11/239), South Africa (9/239), Egypt (8/239), the Netherlands (8/239), Italy and Mexico (5/239 each), Chile, Portugal, and Romania (4/239 each), France, Japan, and Kenya (3/239 each), Australia, Ireland, New Zealand, Slovakia, and the United Arab Emirates (2/239 each), and Argentina, Colombia, Indonesia, Slovenia, Sweden, and Vietnam (1/239 each). Participants represented different professional roles and levels of experience, although most were software developers or engineers (197/239). Others worked in data science or machine learning (16/239), management or technical leadership (8/239), testing (7/239), or related roles (11/239). Professional experience ranged from less than one year to more than 15 years, with the largest group reporting three to five years (81/239). This variation allowed us to capture perspectives from professionals at different career stages. Most participants reported considerable (139/239) or extensive (62/239) experience with AI, while 38/239 had some or very little experience. AI use was frequent, with 101/239 using it several times a day and 92/239 daily. Participants worked in organizations ranging from fewer than 10 to 5,000 or more employees. Formal training on responsible AI use was reported by 118/239 participants, while 116/239 had received no such training and five were unsure. Regarding gender, 167/239 identified as men, 69/239 as women, and three reported another identity or preferred not to disclose. Although the sample is not representative of the broader software engineering population, it includes professionals with different levels of experience, AI familiarity, usage patterns, and organizational backgrounds. These characteristics provide useful context for interpreting their perceptions of technical understanding, problem solving, and critical evaluation when working with AI.

\subsection{RQ1: Perceived Influence of AI on Technical Understanding, Problem Solving, and Critical Evaluation}
\label{sec:rq1}

\begin{figure*}[!t]
    \centering
    \includegraphics[width=0.8\textwidth]{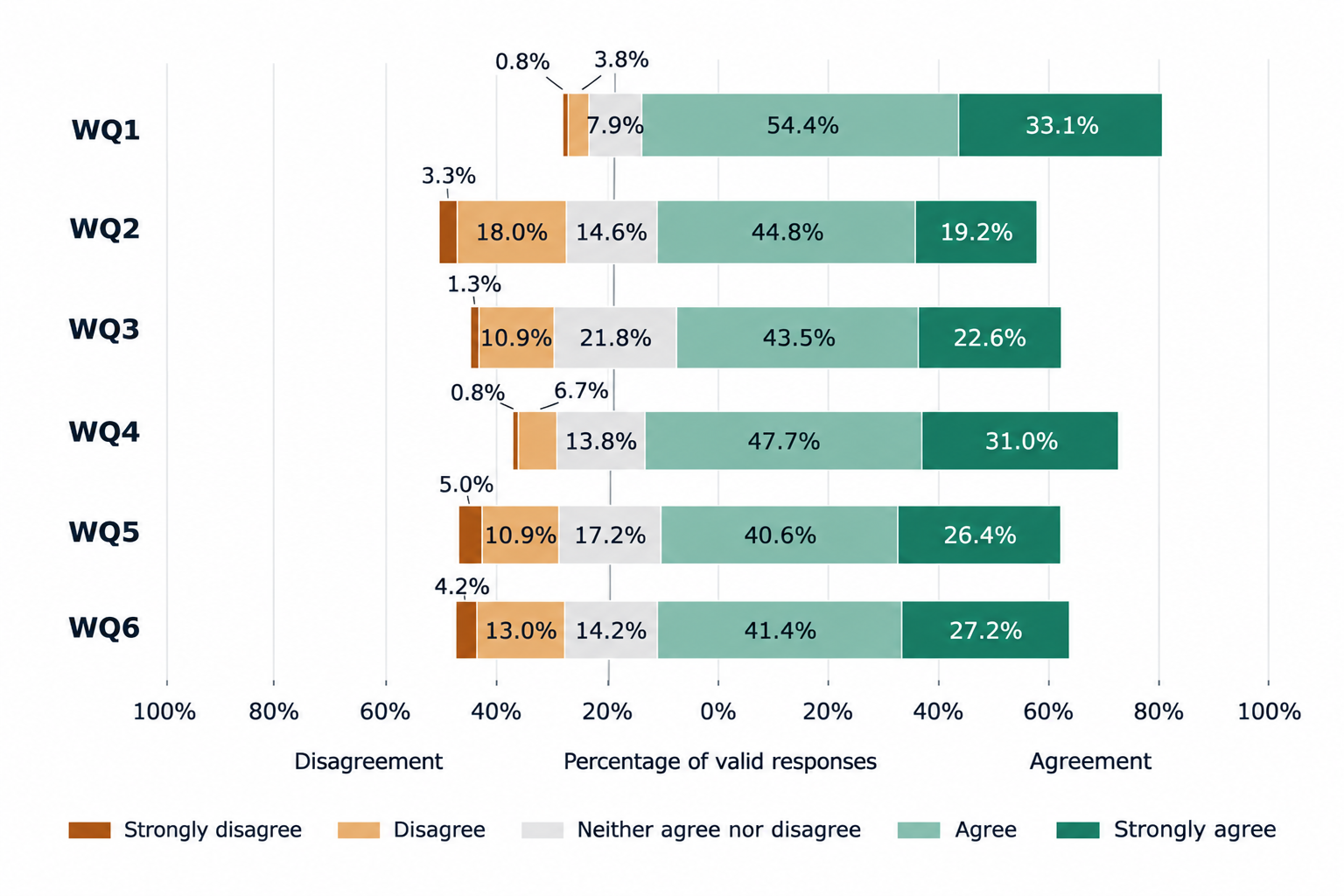}
    \caption{Software professionals' perceptions of AI's influence on technical understanding, problem solving, and critical evaluation practices ($N=239$). WQ1--WQ6 correspond to the questionnaire statements in Table~\ref{tab:questionnaire}.}
    \label{fig:likert}
\end{figure*}

Figure~\ref{fig:likert} presents participants' perceptions of AI's influence on three aspects of their work: technical understanding, problem-solving skills, and critical evaluation practices. Overall, our findings show that software professionals view AI as both a resource that supports their reasoning and a means of reducing the effort required to complete technical work. While participants commonly reported benefits for understanding technical concepts (WQ1) and problem solving (WQ5), many also acknowledged completing tasks without full understanding (WQ2) and spending less effort on technical details (WQ6). At the same time, most reported maintaining critical evaluation practices (WQ3, WQ4). These results suggest that the perceived influence of AI is not exclusively positive or negative, but involves different ways of engaging with technical work.

\textbf{Technical understanding (WQ1, WQ2, WQ6).} Most participants (87.5\%) agreed that AI helps them understand difficult technical concepts (WQ1). However, 64.0\% also reported that AI sometimes allows them to complete technical work without fully understanding it (WQ2), while 68.6\% indicated that AI has reduced the effort they spend understanding the technical aspects of their work (WQ6). These responses suggest that professionals recognize AI as a resource for understanding technical concepts, but also acknowledge that they sometimes complete tasks without engaging as deeply with the underlying technical details.

\textbf{Problem-solving skills (WQ5).} About two thirds of participants (67.0\%) agreed that AI has improved their debugging and problem-solving skills (WQ5). However, 17.2\% neither agreed nor disagreed, and 15.9\% disagreed. Although most participants perceived improvements, these benefits were not reported by everyone. Furthermore, the responses to WQ2 and WQ6 suggest that perceived improvements in problem solving can coexist with reduced effort to understand technical work.

\textbf{Critical evaluation practices (WQ3, WQ4).} Most participants (78.7\%) reported critically evaluating AI-generated code before using it (WQ4), while 66.1\% indicated that they treat AI-generated answers as a starting point rather than a final solution (WQ3). These findings suggest that many professionals continue to participate in evaluating and refining AI outputs. However, the survey captures their reported practices rather than the quality or effectiveness of these evaluations.

\subsection{RQ2: Differences in Perceptions by AI Usage Frequency}
\label{sec:rq2}

\begin{figure*}[!t]
    \centering
    \includegraphics[width=0.85\textwidth]{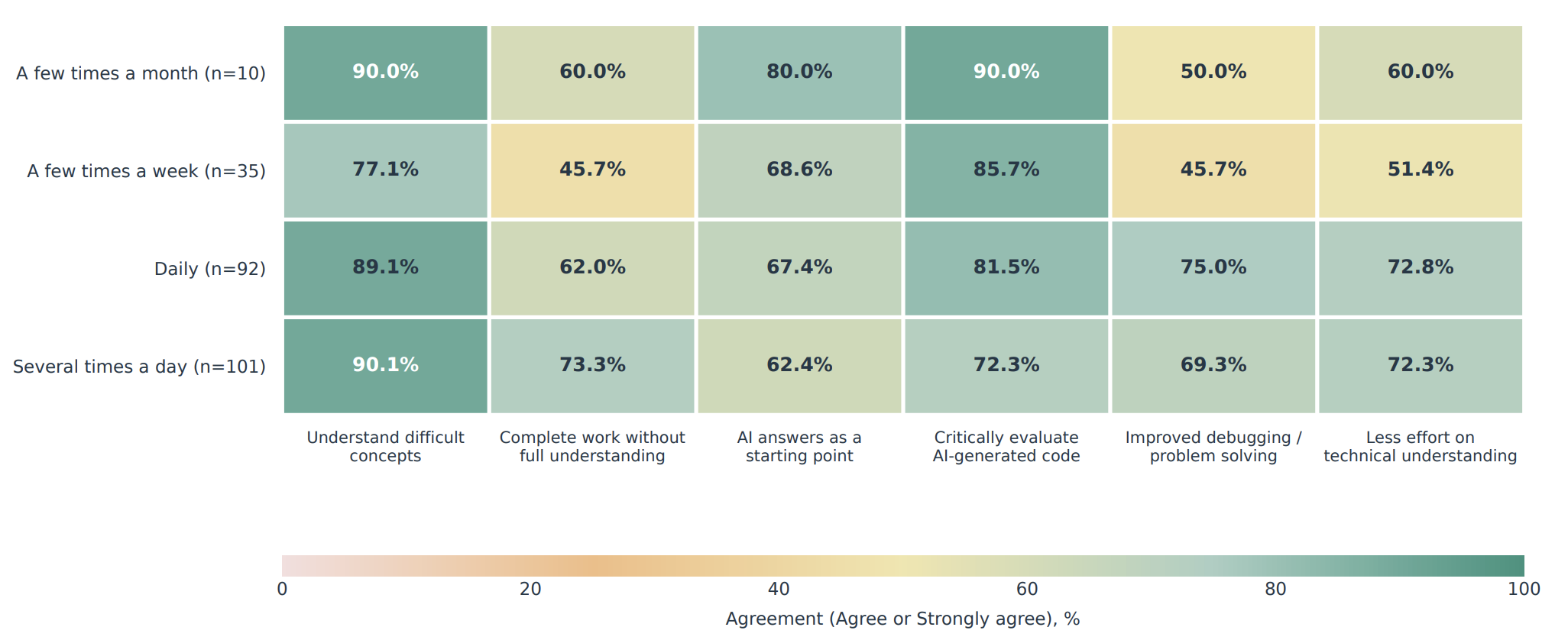}
    \caption{Agreement with the six statements (WQ1--WQ6) by frequency of professional AI use ($N=238$). Percentages represent participants who agreed or strongly agreed with each statement. The participant reporting AI use less than once a month ($n=1$) was excluded from this comparison.}
    \label{fig:heatmap}
\end{figure*}

Figure~\ref{fig:heatmap} compares participants' perceptions across four AI usage frequencies, ranging from a few times a month to several times a day. Daily and several times daily users more commonly reported improvements in problem solving, but also greater agreement with completing work without full understanding and spending less effort on technical details. Meanwhile, the most frequent users reported lower agreement with critically evaluating generated code. These patterns suggest that frequency of AI use may be associated with different levels of reliance on generated solutions and engagement with technical work. However, the results reflect differences between groups rather than changes in individual professionals over time.

\textbf{A few times a month (n=10).} Most participants in this group agreed that AI helps them understand difficult technical concepts (90.0\%, WQ1). They also reported using AI-generated answers as a starting point (80.0\%, WQ3) and critically evaluating generated code (90.0\%, WQ4). However, only half perceived improvements in debugging and problem-solving skills (50.0\%, WQ5). Meanwhile, 60.0\% acknowledged completing technical work without fully understanding it (WQ2), and the same proportion reported spending less effort understanding technical aspects of their work (WQ6). Although these responses suggest that occasional users perceive benefits while remaining involved in evaluating AI outputs, the small number of participants limits what we can infer from this group.

\textbf{A few times a week (n=35).} Weekly users reported lower agreement with several statements. While 77.1\% agreed that AI helps them understand difficult concepts (WQ1), only 45.7\% perceived improvements in debugging and problem solving (WQ5). The same proportion acknowledged completing work without full understanding (WQ2), while 51.4\% reported spending less effort on technical understanding (WQ6). At the same time, 85.7\% reported critically evaluating generated code (WQ4), and 68.6\% used AI answers as a starting point (WQ3). Compared with daily users, this group reported fewer perceived improvements in problem solving and less agreement that AI reduces the effort required to understand technical work.

\textbf{Daily (n=92).} Among daily users, perceived benefits for technical work were more common. Most agreed that AI helps them understand difficult concepts (89.1\%, WQ1), and 75.0\% reported improvements in debugging and problem-solving skills (WQ5), compared with 45.7\% of weekly users. However, 62.0\% also acknowledged completing work without fully understanding it (WQ2), while 72.8\% reported spending less effort understanding technical aspects of their work (WQ6). Most participants continued to report critically evaluating AI-generated code (81.5\%, WQ4), and 67.4\% treated generated answers as a starting point (WQ3). These findings suggest that daily users perceive considerable benefits from AI while also reporting greater reliance on it for completing technical tasks.

\textbf{Several times a day (n=101).} The most frequent users reported the highest agreement that AI helps them understand difficult concepts (90.1\%, WQ1). However, they also reported the highest agreement with completing technical work without fully understanding it (73.3\%, WQ2). A similar proportion (72.3\%) indicated that AI reduced the effort they spend understanding technical aspects of their work (WQ6). Perceived improvements in debugging and problem solving remained common (69.3\%, WQ5), although agreement was lower than among daily users (75.0\%). Interestingly, this group reported the lowest agreement with critically evaluating generated code (72.3\%, WQ4) and using AI answers as a starting point (62.4\%, WQ3). While most still reported evaluating AI outputs, these responses suggest that professionals using AI several times a day may approach generated solutions differently from those using it less frequently.

\textbf{Differences across usage frequencies.} Comparing weekly, daily, and several times daily users reveals two patterns. First, agreement that AI allows professionals to complete work without full understanding (WQ2) increased from 45.7\% to 62.0\% and 73.3\%, respectively. Second, agreement with critically evaluating AI-generated code (WQ4) decreased from 85.7\% to 81.5\% and 72.3\%. Perceived improvements in debugging and problem solving (WQ5) were also more common among daily (75.0\%) and several times daily users (69.3\%) than weekly users (45.7\%). However, the highest agreement occurred among daily users, suggesting that perceived benefits do not increase consistently with usage frequency. Similarly, reduced effort on technical understanding (WQ6) was reported by 51.4\% of weekly users, compared with 72.8\% of daily users and 72.3\% of those using AI several times a day.

\section{Discussion}
\label{sec:discussion}

Our findings reveal a tension between the benefits software professionals associate with AI and the extent to which they remain engaged in technical reasoning. AI can support understanding and problem solving while also allowing professionals to complete tasks without fully understanding their solutions. This tension becomes more relevant when considering differences across usage frequencies and the responsibilities professionals retain when working with AI.

\subsection{AI Assistance and Human Reasoning}

What does it mean to become better at solving problems with AI? Software professionals frequently use LLMs to understand unfamiliar code, investigate errors, and obtain explanations~\cite{santos2025model}. Participants in our study also perceived improvements in technical understanding and problem solving. Yet, many acknowledged that AI enables them to complete work without fully understanding it and reduces the effort they spend on technical details. This raises a distinction between becoming more capable of solving problems independently and becoming more capable of obtaining solutions through AI assistance. Consider a debugging task. A developer who receives an explanation of an error may gain knowledge that can be applied to future problems. Another developer may accept the proposed correction and continue working without understanding the cause. Both approaches can support task completion, but they provide different opportunities for learning. Similar tensions between productivity and professional growth have been reported in previous research~\cite{maatta2026generative}. Our results complement these observations by showing that perceived benefits for technical capabilities coexist with reduced engagement in understanding technical work. However, spending less effort understanding technical details does not necessarily indicate a loss of competence. Developers already rely on libraries, frameworks, and abstractions without investigating every implementation detail. AI may extend this division of labor, allowing professionals to concentrate on other development activities. The question is which aspects of technical reasoning can be delegated without compromising the ability to understand, evaluate, and maintain the resulting solutions. Our survey cannot determine whether AI assistance strengthens or weakens independent problem-solving abilities, but it identifies a distinction that matters when evaluating human-AI complementarity and professional skill retention.

\subsection{Critical Evaluation and Reliance on AI}
Software professionals do not appear to treat AI-generated solutions as unquestionable answers. Most participants reported critically evaluating generated code and using AI responses as starting points rather than final solutions. This is consistent with previous research showing that developers modify, verify, and sometimes discard generated code~\cite{santos2025model}. These practices indicate that professionals generally perceive themselves as retaining responsibility for assessing AI contributions. However, reporting critical evaluation does not establish how thoroughly professionals assess generated solutions. Checking whether code compiles differs from understanding its assumptions, investigating potential defects, or determining whether an implementation meets system requirements. A developer may consider a solution sufficiently reviewed after running a few tests, while another may investigate its logic and compare alternative implementations. Both may report critically evaluating AI outputs, despite engaging in different forms of verification. This distinction becomes relevant when considering research on AI reliance. Previous experiments found that explanations can increase reliance on both correct and incorrect LLM responses~\cite{kim2025fostering}. Our findings complement this evidence by showing that professionals commonly report evaluation practices, although we cannot determine whether these practices prevent inappropriate reliance. For human-AI collaboration, the question extends beyond whether professionals remain involved in evaluating AI contributions. Their ability to question technical decisions, identify incorrect solutions, and justify their acceptance also matters.

\subsection{Does More Frequent AI Use Mean Greater Reliance?}
Using AI more frequently does not necessarily correspond to greater perceived benefits. While daily users reported stronger improvements in problem solving than weekly users, this pattern did not continue among those using AI several times a day. More frequent users also reported greater agreement with completing work without full understanding and lower agreement with critically evaluating generated code. One possible explanation is that frequent AI use changes how professionals distribute technical work. A developer who regularly delegates debugging tasks may focus on whether a proposed correction works rather than investigating its underlying cause. However, differences in task complexity, professional experience, and working practices may also explain these patterns. Our survey cannot determine whether frequent AI use changes these behaviors. Previous research has demonstrated that individuals may accept AI recommendations despite contradictory information~\cite{klingbeil2024trust}. Our findings complement this evidence by identifying differences in reported technical engagement across usage frequencies.

\subsection{Rethinking Complementarity in Human-AI Collaboration}
The coexistence of perceived benefits and reduced technical engagement raises questions about what complementarity means in human-AI collaboration. AI may help professionals solve problems while reducing their involvement in understanding the resulting solutions. Delegating technical work can be appropriate, but limited understanding may also affect professionals' ability to evaluate and modify AI contributions. This distinction extends to human oversight. Professionals may remain responsible for approving generated solutions without fully understanding the technical decisions behind them. \textbf{Our findings show that perceived improvements in technical capabilities coexist with reduced effort toward understanding, while reported evaluation practices vary across usage frequencies.} As AI systems assume greater autonomy, research should investigate how professionals retain the knowledge and judgment needed to evaluate decisions, intervene when necessary, and remain accountable for delegated work.

\subsection{Implications for Research and Practice}

Our findings have implications for how software organizations support technical understanding and evaluate human-AI collaboration. Although professionals perceive benefits from AI assistance, completing tasks without full understanding and differences in reported evaluation practices deserve attention. Organizations should encourage professionals to investigate generated solutions and understand the technical decisions behind them, rather than treating task completion as evidence of understanding. Established verification practices, including code review and testing, should also consider whether professionals can explain and justify the solutions they approve. Furthermore, assessing reliance requires looking beyond usage frequency to consider which tasks are delegated, what technical understanding professionals retain, and how they evaluate AI outputs. For research, our findings motivate further investigation of how different forms of AI assistance relate to technical understanding and independent problem solving. Observational studies could compare professionals who use AI for explanations with those who delegate complete implementations, assessing their ability to understand solutions and identify errors. Longitudinal studies could investigate whether repeated AI assistance is associated with changes in technical competence and skill retention.

\section{Conclusion}

AI is now part of how software professionals understand technical problems, develop solutions, and evaluate their work. However, how AI assistance influences their engagement with technical reasoning remains underexplored. To investigate this relationship, we surveyed 239 software professionals from 30 countries and observed that: (1) professionals perceive improvements in their technical understanding and problem-solving abilities, while also acknowledging that AI enables them to complete tasks without fully understanding the underlying technical details. Most participants also reported critically evaluating AI outputs before using them; and (2) professionals who use AI more frequently were more likely to report completing tasks without fully understanding them and less likely to report critically evaluating generated solutions. However, more frequent use was not consistently associated with greater perceived improvements in problem solving. Our findings raise an important question as AI systems assume greater autonomy in software development: how much technical understanding must professionals retain to evaluate AI contributions and remain responsible for the work performed by these systems? \textbf{Novelty and Significance.} This study raises empirical evidence that perceived improvements in technical capabilities coexist with reduced effort toward understanding technical work. Examining these perceptions across different frequencies of AI use reveals differences in reported evaluation practices and shows that more frequent use does not necessarily correspond to greater perceived benefits. Our findings advance the understanding of human-AI complementarity by questioning whether improvements in task completion reflect greater technical competence and whether reported critical evaluation indicates effective human oversight. \textbf{Future Work.} We are extending this research to investigate other factors affecting human-AI collaboration in software engineering, with a focus on task delegation and over-trust. We aim to understand how professionals decide which responsibilities to assign to AI, how they evaluate generated solutions, and under what circumstances reliance on AI may exceed trust levels.

\bibliography{references}
\end{document}